\documentclass[preprint]{aastex701}
\usepackage{latexsym,amsmath,amssymb}
\usepackage{graphics,graphicx}
\usepackage{natbib}
\usepackage{rotating}
\usepackage{enumitem}
\usepackage{lipsum}

\newcommand{\pripri}{$^{\prime\prime}$}

\def \rchisq {$\chi_{\nu} ^{2}$}
\newcommand{\msun}{$M_{\odot}$}

\newcommand{\lumcgs}{ergs~s$^{-1}$}
\newcommand{\chisq}{$\chi ^{2}$}

\newcommand{\gaia}{\textit{Gaia}}

\newcommand{\xmm}{\textit{XMM-Newton}}

\newcommand{\cha}{\textit{Chandra}}

\begin{document}

\title{Discovery of Possibly Resonant Quasi Periodic Oscillations Using the \xmm\ Observatory Data of  Dwarf Nova Z Cha in Quiescence}

\author[0000-0001-6135-1144]{\c{S}\"olen Balman}
\altaffiliation{Corresponding Author}
\affiliation{Department of Astronomy and Space Sciences, Faculty of Science,  Istanbul University, Beyazit, 34119, Istanbul, Turkey}
\affiliation{Kadir Has University, Faculty of Engineering and Natural Sciences, Cibali 34083, Istanbul, Turkey}
\email[show]{solen.balman@gmail.com, solen.balman@istanbul.edu.tr}

\begin{abstract}

I present a study of  broadband noise and quasi-periodic oscillations (QPOs) in the quiescent dwarf nova, Z Cha using the \xmm\ Observatory in the 0.3-10.0 keV range.
Such QPOs are important for the  diagnosis of  disk structure in Z Cha and other dwarf novae.  I discover two QPOs using the archival \xmm\  EPIC data at 4.55$\pm$0.15 mHz (QPO1) and 7.8$\pm$0.4 mHz (QPO2). I find a corresponding  QPO in the simultaneous OM data (optical B-band) at 4.9$\pm$0.4 mHz and its second harmonic at 10.3$\pm$0.3 mHz which is comparatively stronger. I show that the significance of these detections are above 3$\sigma$. The broadband noise can be modeled with Lorentzians as in other X-ray binaries with a broad component in the X-rays and the optical B-band besides the detected narrow QPO components. I suggest the QPOs are a result of  perturbation of the inner advective hot flow torus \citep[see][]{2024Balman} via interaction/impact of stream-overflow from L1, causing the torus to precess and oscillate. I calculate a range of  1.57-1.81 for the possible resonances between the two X-ray QPOs using errors at 90\% confidence level on the central frequencies. Such mHz QPOs are too slow to be originating from an X-ray emitting standard boundary layer and thus consistent with the inferred existence of advective hot flow torus and perturbation of it by the stream-overflow from L1. 
It is possible that some of the similar mHz QPOs found in the low hard states of black hole Low-Mass X-ray Binaries, may be created in a similar mechanism.

\end{abstract}



\section{Introduction}\label{intro}

Z Chamaeleontis (Z Cha)  is a dwarf nova of SU UMa sub-class \citep{1978Bateson,1979Smak} belonging to nonmagnetic cataclysmic variables (CVs) \citep{1995Warner}.  The binary is highly inclined with i = 81$^{\circ}$.6–81$^{\circ}$.9 \citep{1986Wood,2007Smak,2019Court}, affecting the optical light curves causing deep (narrow) eclipses.  It has a complex eclipse structure which is a superposition of total eclipses of both the WD and the bright spot, accretion impact zone \citep{1974Warner,1979Bailey}.
Z Cha shows normal outbursts ($\Delta$m=3.1, lasting a few days, recurrence 85 d) and superoutbursts ($\Delta$m=3.6, lasting about 10 d, recurrence 280 d) \citep{1978Bateson,1980Vogt,1991Kuulkers,2008Smak}.  Its orbital period is 1.79 hr  (0.0744993048 d), the white dwarf (WD) mass is 0.79-0.82 \msun, and the donor mass is 0.15 \msun, with a mass ratio q = 0.2 \citep{1986Wood,1988Wade,2002Baptista,2007Smak,2019McAllister,2019Court}.  It shows superhumps during superoutbursts that are  3\%-4\% larger than the orbital period \citep{2015Kato}.  \gaia\ archive yields a distance of 120$\pm$33 pc for Z Cha. 
There is a hint of  hysteresis  in the eclipse depth versus  persistent rate of Z Cha during outburst in the optical \citep{2019Court}. In the peak of outburst, accretion disk dominates the UV and optical light curves with an accretion rate  of 1$\times$10$^{-9}$ \msun\ yr$^{-1}$ at 5$\times$10$^{33}$ \lumcgs\ and  the quiescent accretion rate is  10$^{-10}$--10$^{-11}$ \msun\  yr$^{-1}$ at 5$\times$10$^{30}$ \lumcgs\  \citep[][and references therein]{2024Balman}.
In the outburst the disk of Z Cha becomes flared with 6$^{\circ}$ \citep{1999Robinson}, disk edge occults the inner parts of the disk and the WD to some extend.  In quiescence, the stream material at L1 overflows the edge of the disk in a manner similar to the eclipse causing it to be heavily veiled in the UV \citep{1994Horne,2012Smak}. In addition, this yields warm absorber effects in the X-rays \citep{2024Balman}.
  
Recently, a detailed spectral analysis of the quiescent and outburst \xmm\  data of Z Cha have been presented by \citet{2024Balman} revealing  a better understanding of state transitions of DN. Results are consistent with the general observational picture where the X-ray luminosities and temperatures are higher in quiescence and a hard X-ray emitting plasma always remains throughout the state transition with no blackbody-like soft X-ray component. The authors find that the  quiescent X-ray emitting plasma is not collisional and not in ionization equilibrium as line diagnosis indicates hot advective extended accretion flows in the inner regions of the disk and this nature persists in outburst where densities increase and temperature decreases.  A band limited noise (BLN) with a break frequency at  1.0$\pm$0.4 mHz is detected  in quiescence \citep{2020Balman}, along with propagation lags  of 112-209 s, showing the transition  into an advective hot flow around 1.5$\times$10$^{10}$ cm (using/assuming $\nu_0 = 1/2\pi (GM_{WD}/R_{in}^3)^{1/2}$). The brightness temperature measurements in quiescence using eclipse mapping techniques in the optical wavelengths imply deviation from standard disk structure around 0.5R$_{L1}$, where R$_{L1}$ (distance between inner Lagrangian point and  the WD) is calculated to be 3.0$\times$10$^{10}$ cm \citep{1990Wood}, yielding a transition radius around 1.5$\times$10$^{10}$ cm which makes the dichotomic disk structure model for Z Cha consistent across wavelengths. 

This paper is the \xmm\ analysis of Z Cha in the time-domain where two Quasi Periodic Oscillations (QPOs) in the mHz range are detected in quiescence. These QPOs also indicate resonance similar to the ones that have been attributed with some general relativistic effects in X-ray binaries. In the next section, I detail the analysis and results. Finally, I discuss the discovery of such QPOs in the context of aperiodic noise variability and oscillations  in CVs and other X-ray binaries (XRBs), suggesting relevant origins and mechanisms. 

\section{Data and Observations}\label{data:obs}

The \xmm\  Observatory \citep{2001Jansen} has three 1500 cm$^2$ X-ray telescopes equipped with European Photon Imaging Cameras (EPIC) at their foci where two use metal oxide semiconductor (MOS) CCDs \citep{2001Turner} and the other pn CCDs \citep{2001Struder} for data recording. The EPIC cameras acquire data in the 0.1--15 keV range. The optical monitor (OM), a photon-counting instrument, is a co-aligned 30-cm optical/UV telescope that works simultaneously with the X-ray telescopes in the optical/UV wavelengths \citep{2001Mason} with an imaging capability in the range 1800--6000~\AA\ using three UV and optical filters.

Z Cha was observed using \xmm\ in quiescence (OBS ID=0205770101) between 2003 December 19 UT 20:46:36 and 2003 December 21 UT 00:52:53 with a duration of $\sim$100 ks and detected at a count rate of 1.1$\pm$0.004 c s$^{-1}$  , 0.36$\pm$0.002 c s$^{-1}$  and 0.34$\pm$0.002 c s$^{-1}$ using EPIC pn, MOS 1 and MOS 2 instruments, respectively. I analyzed the pipeline-processed data using \xmm\ Science Analysis Software (SAS) version 17.0.0-21.0.0 . The pipeline-processed events were also checked using the SAS task {\tt epproc} and {\it emproc}. Data (single- and double-pixel events, i.e., patterns 0–4 with Flag=0 option for pn and patterns $\le$ 12 for MOS) were extracted from a circular region of radius 35\pripri--40\pripri\ for pn, MOS1 and MOS2 in order to calculate light curves. The background events were extracted from a source-free zone close to the source and normalized to the same extraction area. EPIC light curves were created with the task {\it evselect} using an energy range of 0.3-10.0 keV. Background-subtracted light curves (pn, MOS1, MOS2) were created using the XRONOS task {\it lcmath}. Note here that there is a SAS task {\it epiclccorr} that creates light curves, since this is a pointed observation of a weak point source, it yields similar/same light curves  produced by  {\it lcmath}. The time resolution of imaging mode of pn CCDs is 70 ms. I checked/cleaned the pipeline-processed/produced event files from existing flaring episodes. I also utilized  the OM data obtained in the  fast imaging mode ($\ge$ 0.5 s time resolution) with the B filter (3980-4334~\AA ).  The OM data were analyzed using the task {\it omfchain} at 0.5 sec bin-time which created 23 observation segments of about 3600 sec each, covering the \xmm\ observation. Further reductions and analysis of light curves were performed using the HEASoft\footnote{https://heasarc.gsfc.nasa.gov/docs/software/heasoft/} (version 6.24-6.32)  which also includes the XRONOS package within the HEASoft distributions.

\begin{table}
\flushleft{
\label{1}
\caption{ The fitted PDS of the \xmm\ light curves of  Z Cha in the frequency range of 0.6 mHz to 65 mHz. Several Lorentzians are used to model PDS components. 
The errors represent 90 $\%$ Confidence Level for a single parameter. The Normalizations are in units of (rms/mean)$^2$. \label{tab1}} 
\begin{tabular}{llllllll}
\hline
\hline
\multicolumn{1}{c}{}  &
\multicolumn{1}{c}{}  &
\multicolumn{1}{c}{parameter}  &
\multicolumn{1}{c}{Lore 1}  &
\multicolumn{1}{c}{QPO1}  &
\multicolumn{1}{c}{QPO2} &
\multicolumn{1}{c}{QPO3} &
\multicolumn{1}{c}{\rchisq\ {\bf (d.o.f.)}} \\
\hline
EPIC &  simultaneous &  $\nu_{central}$ (mHz)& 1.1$\pm$0.2 & 4.55$\pm$0.15 &  7.8$\pm$0.4 & N/A &  1.37 (36) \\
                      &                &  FWHM (mHz) & 1.3$\pm$0.1  & 0.6$\pm$0.2  & 2.0$\pm$0.5  &  N/A  &   \\
                       &       &  Norm   ($\times10^{-3}$) &  54.4$\pm$6.6 &  18.7$\pm$5.7 &  13.7$\pm$3.1 &  N/A &   \\  
                       \hline       
EPIC & merged events &  $\nu_{central}$ (mHz) & 1.0$\pm$0.2 & 4.53$\pm$0.11 & 7.6$\pm$0.3 & N/A &  1.5 (37) \\
                      &               &  FWHM (mHz) &   1.7$\pm$0.2 &  0.65$\pm$0.19 & 1.6$\pm$0.6 &  N/A  &   \\
                       &              &  Norm  ($\times10^{-3}$) & 46.0$\pm$3.9 &   20.7$\pm$5.0 & 10.0$\pm$3.0  &  N/A  &   \\    
                       \hline     
OM  &  in sequence   & $\nu_{central}$ (mHz)& 0.87$\pm$0.11 & 4.9$\pm$0.4 & 7.5$\pm$0.3 &  10.3$\pm$0.3 & 1.7 (43)\\
                      &           &  FWHM (mHz) &  0.7$\pm$0.10 & 1.4$\pm$0.6 & 0.26$\pm$0.16  &  0.7$\pm$0.3 &   \\
                       &           &  Norm  ($\times10^{-3}$) & 38.5$\pm$7.4   & 1.7$\pm$0.5  &  1.4 (fixed) & 2.7$\pm$1.0  &   \\         
\hline
EPIC$+$OM & simultaneous & $\nu_{central}$ (mHz)& 1.1$\pm$0.2 & 4.55$\pm$0.15 &  7.7$\pm$0.3 & N/A & 0.94 (36)\\
                      &                     &  FWHM (mHz) & 1.5$\pm$0.2  & 0.55$\pm$0.20  &   1.8$\pm$0.5&  N/A &   \\
                       &                &  Norm  ($\times10^{-3}$) & 53.7$\pm$5.0  &  19.2$\pm$6.0 & 13.7$\pm$3.5  &  N/A  &   \\    
                       \hline                 
\end{tabular}
}
\end{table}

\section{Analysis and Results}\label{analysis-results}

X-ray light curves of Z Cha were prepared using the standard procedures described in Sec.~\ref{data:obs}. The total EPIC and the optical B-band light curves of Z Cha have been included in \citet[Fig.1,4]{2011Nucita}, and is  omitted from this paper because they are the same.  Next, the light curves I have calculated, were used to derive power density spectra (PDS). PDS were calculated with Fourier transforms using a Miyamoto normalization \citep{1991Miyamoto,1990Belloni} in terms of fractional rms amplitude squared  as $P_j=2|A_j|^2 /(N_{ph}C$) where $A_j=\sum x_n e^{i w_j t_n}$. This normalization method defines t$_n$ as the time label for each time bin, x$_n$ as the number of counts in these bins, N$_{ph}$ as the total number of photons in each light curve, and C as the average count rate in each time segment used to construct the separate power spectra. During the analysis, several PDS were averaged and  a constant white noise level was subtracted from the stacked and averaged power spectra. Note here that the constant noise levels were fitted to the PDS out to the nyquist frequency, then subtracted. PDS were calculated using the {\it powspec} task and the fits have been performed within the XRONOS software. Resulting PDS showed rms fractional variability of the time series in units of  (rms/mean)$^2$/Hz ($P_\nu$ versus $ \nu$ prescription). In order to use integrated power spectra ($\nu P_\nu$ versus $\nu$ ), the rms fractional variability per Hertz  was multiplied by  the frequencies at which they were calculated yielding rms fractional variability per mean squared. I fit the calculated final PDS, which show the broadband noise and the QPO structures, using 3-5 Lorentzian models. The fitted Lorentzian function can be described as $F(y)=P3\times(1.+[2.(x-P1)/P2]^2)^{-1}$ where P1 is the central frequency, P2 is the full width at half maximum (FWHM) of the Lorentzian and P3 is the fit normalization.

\begin{figure}
\begin{center}
\vspace{-0.3cm}
\includegraphics[width=10cm,height=6.5cm]{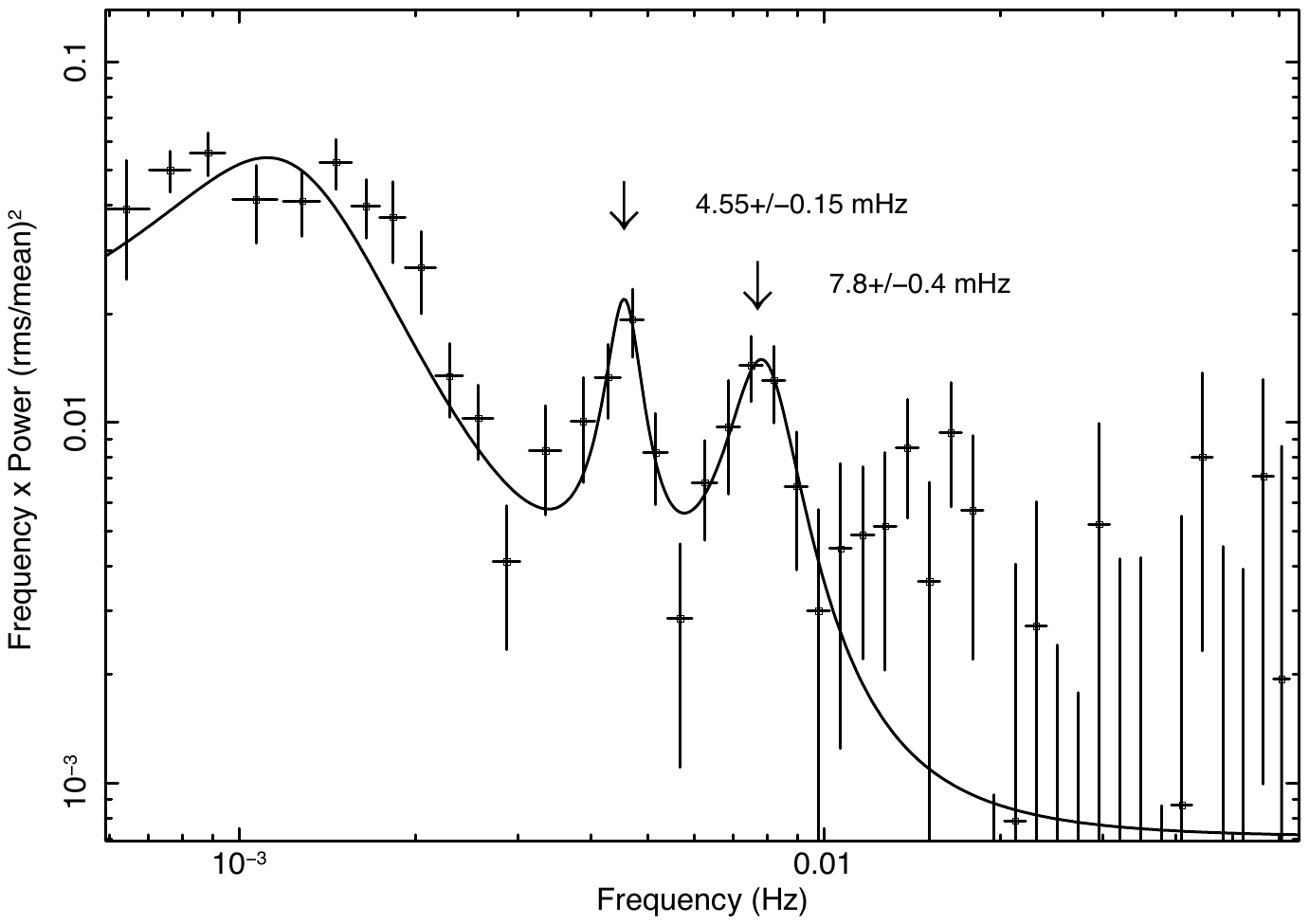}

\vspace{-1.cm}
\includegraphics[width=10cm,height=6.5cm]{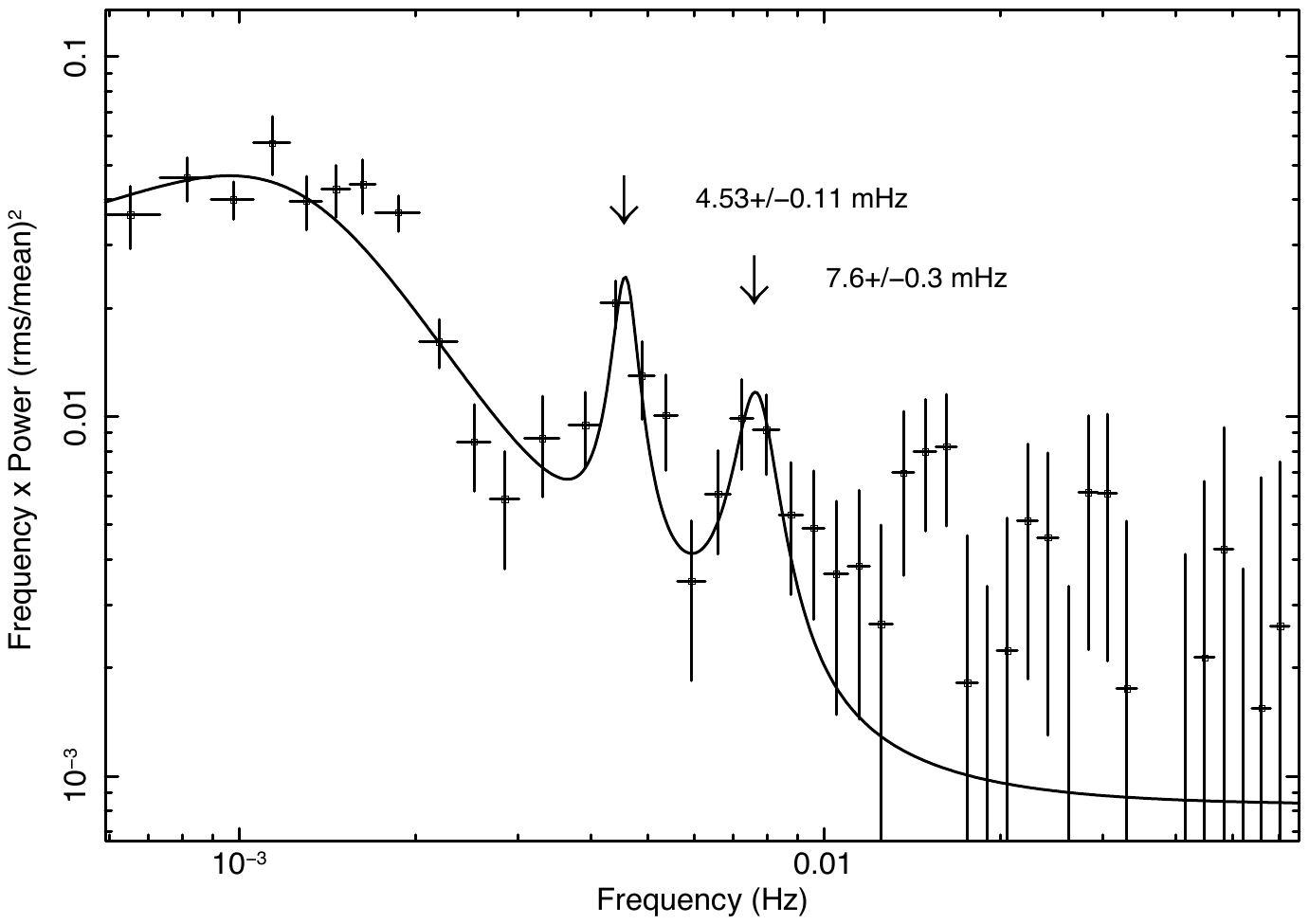}

\vspace{-1.cm}
 \includegraphics[width=10cm,height=6.5cm]{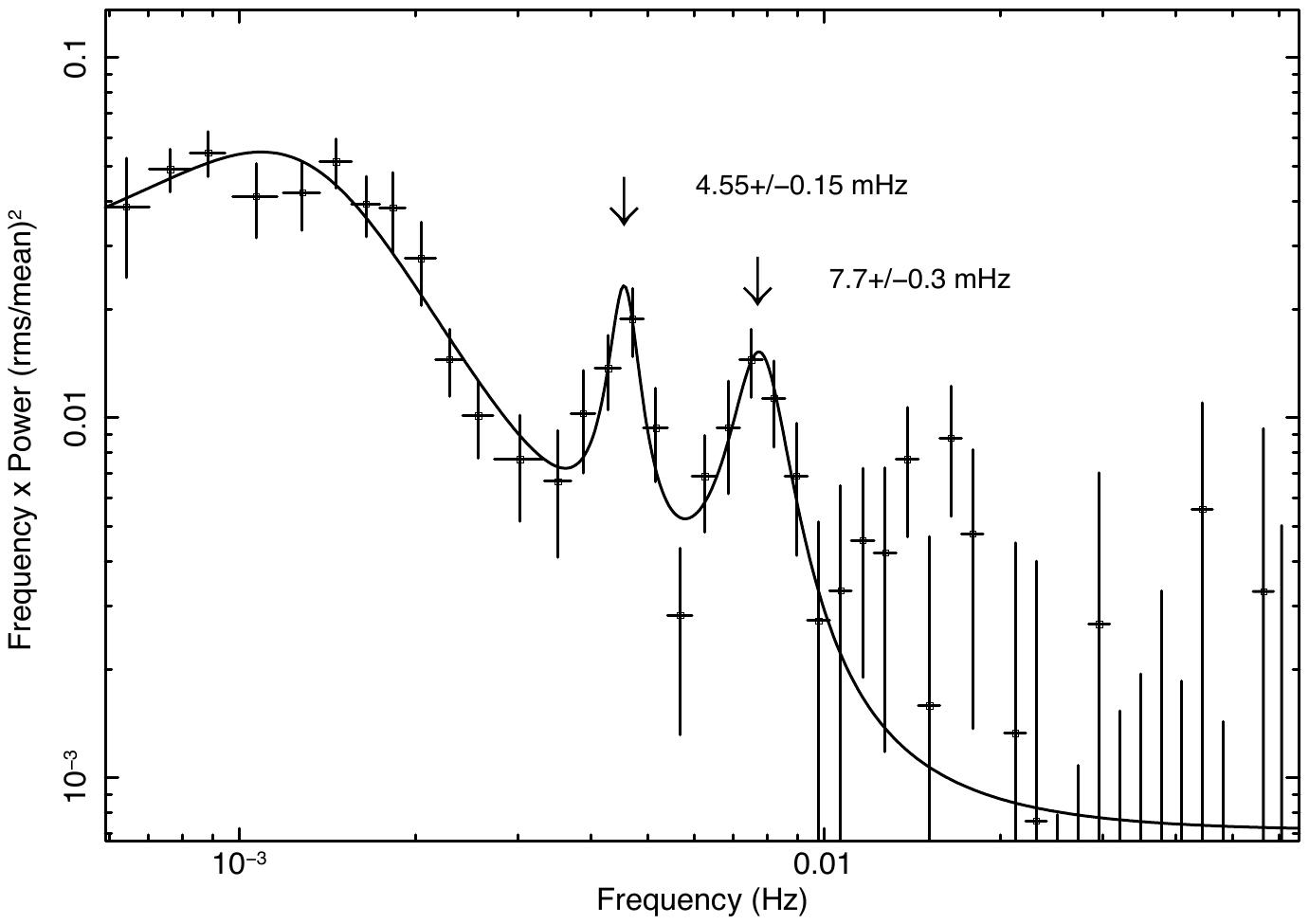} 
 
\vspace{-0.7cm}
    \caption{PDS of Z Cha in quiescence obtained from the \xmm\ data. The top panel is the fitted PDS created from simultaneous analysis of only the EPIC (pn and MOS 1,2) light curves. The middle panel is the EPIC PDS obtained via merging event  files of pn, MOS 1 and MOS 2 and creating a light curve from the merged data.  The bottom panel is the  PDS calculated by using the EPIC (pn and MOS 1,2) and the OM light curves (simultaneously).}
    \label{Balman:x-pow}
  \end{center}
\end{figure}

Figure~\ref{Balman:x-pow} shows the final stacked and averaged PDS using the \xmm\ data of Z Cha in quiescence.  I used mainly N=2048 frequency bins to create the individual PDS (for all analyses) with 3, 4, 8 sec time-binning in the light curves. This  yielded 17, 13, 7 averaged PDS (i.e., respectively) for the final PDS calculated using {\it powspec} task of XRONOS. To improve signal-to-noise in general and at higher frequencies, all PDS were logarithmically (geometrically) rebinned using {\it powspec} (with rebin = -1.08), where consecutive bin widths increase by a constant factor of 1.08 $(\Delta f_k = 1.08\,\Delta f_{k-1}$, rounded to an integer number of fundamental Fourier frequencies.

I detected broadband noise in one wide Lorentzian (BLN) and two robust narrow QPO structures; QPO1=4.55$\pm$0.15 mHz and QPO2=7.8$\pm$0.4 mHz. I have not derived any of these QPOs in the outburst data.  Top panel of Figure~\ref{Balman:x-pow} shows the stacked and averaged PDS using only the EPIC X-ray data (EPIC pn, MOS 1, and 2 light curves are analyzed, simultaneously utilizing {\it powspec}). The middle panel displays  the PDS obtained by merging all EPIC event files using the SAS task {\it merge}  and creating one light curve using the merged event file.  The final PDS in the bottom panel is calculated using the EPIC (pn and MOS 1,2) and the OM light curves, simultaneously, when running the {\it powspec} task, where each EPIC and total OM light curve are treated separately calculating PDS simultaneously and averaging them.  Note that the nyquist frequency of the plots in Figure~\ref{Balman:x-pow} is 62.5 mHz for top and bottom panels and 167 mHz for the middle panel. All PDS are displayed out to 65 mHz for completeness where after about 15 mHz, the powers are scattered with large error bars consistent with no reliable rms variability.  All these analysis approaches yield similar final PDS (see top, middle and bottom panels in Figure~\ref{Balman:x-pow}). Note that in this process no light curves are averaged together.  I have fit these final average PDS (in Figure~\ref{Balman:x-pow}) using three  Lorentzians  (five for OM light curves) and obtained the results in Table~\ref{tab1}.  I caution that the second low frequency broad Lorentzian component for the OM PDS is not listed in Table~\ref{tab1}.

\begin{figure}
\begin{center}
\vspace{-0.3cm}
\includegraphics[width=10cm,height=6.5cm]{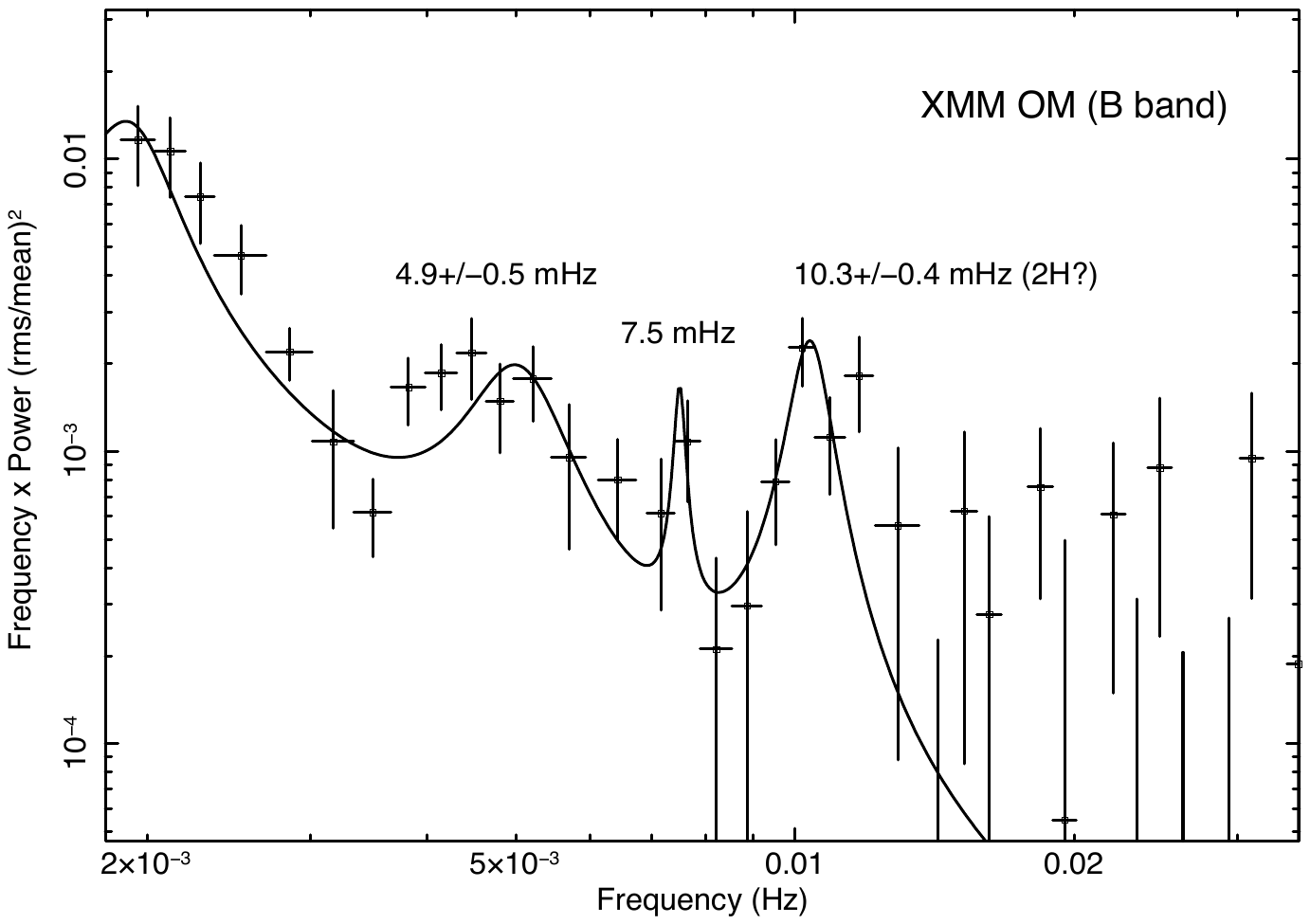} 
\vspace{-0.7cm}
    \caption{Optical PDS of Z Cha in quiescence focused on the QPO features, obtained using the B-band OM data of the \xmm\ Observatory (it is stack-averaged, see text). Black solid line is the fitted curve showing four different Lorentzians. The highest frequency peak is  the second harmonic of QPO1 which is QPO3,  other than the wide Lorentzian BLN (referred as L2 in the text) .  QPO2 is only marginally seen at a single point. }
    \label{Balman:op-pow}
   \end{center}
\end{figure}

 Figure~\ref{Balman:op-pow} shows the stack-averaged \xmm\ OM PDS (optical B-band; 13 averaged PDS) utilizing the {\it powspec} task with N=2048 frequency bins for each PDS (with a time binning of 3 sec and a nyquist frequency of 170 mHz).  I logarithmically binned the PDS with a factor R=1.05  in accord with the X-ray PDS, next I fit five Lorentzians to this average OM PDS. The results are similar to X-rays with QPO1=4.9$\pm0.4$ mHz. However, the other oscillation at QPO2=7.5$\pm$0.3 mHz  is marginal, thus insignificant. On the other hand, the second harmonic of QPO1 (optical detection) labeled QPO3=10.3$\pm$0.3 mHz in Table~\ref{tab1}, is significantly detected along with QPO1.  Table~\ref{tab1} lists four of the Lorentzians that are fitted  to the optical B-band PDS. There is a fifth embedded broad Lorentzian  noise component  L2 that improves the fit to the OM PDS when added. The parameters are  {\it f$_c$}=1.9$\pm$0.2 mHz, FWHM=0.58$\pm$0.15 mHz, and normalization is 0.01$\pm$0.003 (rms/mean)$^2$. This broad noise component does not exist in the X-rays and has not been displayed in Table~\ref{tab1} to avoid confusion. A part of this component is recovered above 3$\sigma$ significance which can be seen as part of the OM PDS in  \appendixautorefname{\ A}.

It is of importance to point out that the rms level of optical PDS and the X-ray PDS are relatively similar, thus the selective analysis using both the X-ray PDS simultaneously with the OM PDS works and to some extend  improves the statistics of the resulting averaged PDS  and the \rchisq\ (see bottom panel of Figure~\ref{Balman:x-pow}  and the last row of Table~\ref{tab1}). If the variability amplitudes in X-ray PDS were significantly different than the optical PDS, then this method would not have worked to improve any detection, but  may have diminished/suppressed the significance. Note that the second harmonic of QPO1, which is recovered in the optical PDS, is not detected in this simultaneous  analysis.

 The eclipses of Z Cha are narrow  (4-5\% of the X-ray and 7-8\% of  the optical mean light curve, folded over the orbital period).These have not been subtracted/omitted from the light curves since the time series are divided into smaller segments (averaged PDS) where each segment may have one or no eclipse, this is true for the OM PDS as well. This method does not yield much statistics for  eclipse effects. A time series that includes several/many eclipses may result in time windows that can yield aliasing. To test eclipse effect, I have used  the merged X-ray event file  (the middle panel in Figure~\ref{Balman:x-pow} shows the PDS) and removed all the eclipse times from the event file and reanalyzed the time series in the same manner as I described in this section. The resulting PDS was remarkably the same with minor shifts in centroids of the QPOs; all well in stated error ranges. Therefore, the analysis methodology presented here yield consistently same results regardless of the eclipses in the data. Moreover, I tested the X-ray time series data for flare or background related QPO or Lorentzian structures by creating light curves of nearby X-ray field sources (two) and directly background light curve of two CCDs. One of the background light curves was obtained from the CCD where Z Cha was pointed at  and the other from the CCD across that (for these I used  the merged event file of EPIC). The background light curves were extracted using a two arc min radius consistent with (and within) the width of an EPIC pn CCD and  had about 11000 photons, each.  I detected no QPOs or any significantly peaked Lorentzian structure at the frequencies of the discovered QPOs using the background light curves or the other close-by sources in the field.

As presented in Table~\ref{tab1}, I find that the central frequency of the first Lorentzian in the X-ray PDS, corresponds to the break frequency found via fitting a broken power law model as calculated in \citet{2020Balman}  and mentioned in Section~\ref{intro}. The optical B-band PDS shows a similar broad Lorentzian (first one) with a similar frequency to the break frequency (see Table~\ref{tab1}), as well.  This supports the correspondence of different  analysis methodologies/modeling  in time series analysis and the propagating fluctuations  model for the consistency of the X-ray and optical B-band break frequencies.

I would like to make a general statement here regarding compact X-ray binaries that the inner most stable orbit (ISCO) is inside the WD and the WD being large in size (0.8\msun, about 7.3$\times$10$^8$ cm in size) constraints the  Keplerian orbits and frequencies to $\sim$ 0.08 Hz or 80 mHz at the higher frequency end which make the global frequency range of all the PDS in this study (and the nyquist frequencies attained) viable.

I tested the significance of these QPO detections and found that I recover the X-ray QPOs (1\&2) and the optical QPO1 and QPO3 on Table~\ref{tab1} over 3$\sigma$ significance whereas QPO2 (X-ray) is not significant in the optical B-band (see \appendixautorefname{\ A} for details on significance calculations). The tests include Markov Chain  Monte Carlo simulation calculations yielding well over 3$\sigma$ significance for the X-ray QPOs.   Last paragraph of \appendixautorefname{\ A} states the exact significances of the detections of all QPOs in the optical and X-rays. 
I have also checked the dynamical power spectrum of the time series utilizing a combined EPIC light curve creating  the PDS  from the X-ray time series data . The dynamical power spectrum shows the time evolution for both of the QPOs (1\&2). They are sporadic in nature (appear-disappear) where QPO2 hints at some form of modulation, but non-conclusive (see \appendixautorefname{\ B} for details).

\section{Discussion and Conclusions}

Compact X-ray binaries exhibit a complicated structure of variability across the electromagnetic spectrum with time scales from milliseconds to years \citep{2006Levine,2018Degenaar,2019Ingram} where the power spectra of the sources indicate several variability components with differing properties \citep{2006Klis,2000Nowak} that correlate with each other and other properties of the source \citep[e.g.,][]{2002Belloni,2004Warner,2019Balman,2021Mendez}.  Several models are proposed to constrain the physical and geometrical properties of the accretion flow using measurements  of break frequencies, rms amplitude and lag spectra (phase/time) \citep[e.g.,][]{2011Ingram,2016Ingram,2020Kylafis,2020Balman,2024Mendez}.  A traditional approach is that PDS of Low-mass X-ray Binaries (LMXBs) are fit with a linear combination of Lorentzian functions \citep[multi-Lorentzian model, e.g.,][and references therein]{2000Nowak,2002Belloni,2024Mendez}.  

In the same line of work and methodology, I treated the \xmm\ light curves of Z Cha in a similar fashion via taking the Fourier transforms calculating PDS, averaging and fitting them with Lorentzians.  My results are listed in Table~\ref{tab1} and I discover two robust QPOs at 4.55$\pm$0.15 mHz  and 7.8$\pm$0.4 mHz. These indicate a resonant structure with ratio in a range 1.57-1.81 at 90\% confidence level errors (using Lorentzian centroid-frequency errors) with about 12\% and 10\% rms, respectively.  The range of resonance ratios are in noticeable resemblance with the resonant oscillations of torii in XRB disks for e.g., fundamental, first and second overtone \citep[cf. Tab.2][]{2018Avellar} and  resonance calculations for  torii in black hole LMXBs, 1.1-2.0 \citep{2016Fragile}) . It is known for LMXBs that the rms amplitude of the Lorentzians increases with energy \citep{2001Mendez,2005Gierlinski,2020Zhang} whereas the observed count rate decreases at high energies and in the lowest energies. 
 I checked to see if the detected X-ray QPOs share similar characteristics with a standard method described as below:

I used only EPIC pn data for calculating light curves so that  sensitivity and energy resolution differences are not produced.  I calculated light curves with  energy ranges that have 10 keV as the final energy.  The initial energies differed starting from 0.5 keV to 0.8, 1.1, 1.5, 2.0, 2.5 and 3.5 keV.  I created PDS from the energy selected light curves exactly in the same manner as written in the analysis  section. I note that these light curves get harder in energy. Next, I have calculated integrated rms in percent for the two X-ray QPOs and created Table~\ref{tab2}.  All calculations are made using {\it Miyamoto} normalization. I have used both the ${\nu}$P$_{\nu}$ (rms$^2$/mean) and P$_{\nu}$  (rms$^2$/mean/Hz) prescription and did the calculations comparatively. I integrated the differential PDS and checked with the integrated PDS to obtain consistency of the calculated \%-rms. For each PDS calculated from a light curve, I subtracted out a certain white noise level.  I fitted Lorentzians in a given frequency range at around the two QPO frequencies (I also checked  inclusion of another power law for plausible extra continuum which did not prove necessary).  As one observes in Table~\ref{tab2} , there is some increase of \%-rms with increasing energy  as depicted/expected in LMXB QPOs. The errors were calculated using the fit normalizations including a consistency check with highest power  bin  at the given QPO frequency and used error propagation with fit normalizations (${\sigma}_{rms}$= ${\sigma}_{norm}$/2$\sqrt{norm}$, where {\it norm} is in $(rms/mean)^2$).  Note that each time a Lorentzian/peak was observed but a significance calculation was not motivated/performed. 
 
 \begin{table}
\label{2}
\caption{The integrated {\it rms} for the two detected QPOs in the X-rays at different energy ranges. The table displays the energy dependence of the QPOs in \%-rms. \label{tab2}} 
\begin{center}
\begin{tabular}{cccc}
\hline
\hline
\multicolumn{1}{c}{Energy Range}  &
\multicolumn{1}{c}{Count Rate}  &
\multicolumn{1}{c}{QPO1}  &
\multicolumn{1}{c}{QPO2} \\
\hline
keV & c s$^{-1}$  &  \% {\it rms} &   \% {\it rms} \\
\hline
0.5-10.0  & 1.03  & 10.6$\pm$0.9 &  9.3$\pm$1.3  \\
0.8-10.0 & 0.84 &  10.5$\pm$0.8 &  9.3$\pm$1.4  \\
1.1-10.0  & 0.65 & 12.0$\pm$1.2 &  9.6$\pm$1.0   \\    
1.5-10.0   & 0.45 & 12.5$\pm$1.2 &  11.1$\pm$1.3   \\            
2.0-10.0   & 0.30 & 12.9$\pm$2.0 &  12.1$\pm$2.3  \\
2.5-10.0  & 0.22 & 13.9$\pm$2.5 &  13.7$\pm$1.7    \\
3.5-10.0   & 0.14 &  15.1$\pm$2.5 &  16.9$\pm$2.7  \\  
\hline
\end{tabular}
\end{center}
\end{table}

Periodic and quasi-periodic variability in DNe have been mainly studied in the optical wavelengths. Dwarf nova oscillations (DNOs),  and QPOs  have been observed since 1972 \citep{1972Warner}. The oscillations can be classified as DNO, 10-30 s, long period DNOs (lpDNOs) 90-175 s, and QPOs 300-2000 s  \citep{2004Warner,2003Warner}.  \citet{2002Mauche-qpo}  investigated the extreme-ultraviolet (EUV) and the soft X-ray oscillations of the dwarf nova SS Cyg in outburst, finding QPOs with frequencies of $\nu_0$ = 0.012~Hz and $\nu_0$ = 0.13~Hz in the EUV, and $\nu_0$ = 0.0090~Hz and $\nu_0$ = 0.11--0.12~Hz in the soft X-rays using \cha\ LETG. These findings have extended the Psaltis, Belloni, and van der Klis\ $\nu_{high}-\nu_{low}$ correlation \citep{1999Psaltis} for neutron stars and black hole LMXBs nearly two orders of magnitude in frequency. This relation suggests that similar mechanisms may produce QPOs in compact object binaries. DNe QPOs are rare in the X-rays and none significantly detected in quiescence till this work.

In both NS and BH LMXBs, QPOs have been observed in a wide range of frequencies categorised as  low-frequency QPOs (LFQPOs), seen between few mHz up to $\sim$ 30 Hz in BHs and $\sim$ 60 Hz in NSs, and high-frequency QPOs (HFQPOs), observed between 100 and 500 Hz in BHs, and from several hundreds Hz up to $>$ 1 kHz in NSs (normally referred as kHz QPOs) \citep[see][]{2017Motta,2020Karpuz}. In particular, the relativistic Lense-Thirring precession is the most promising mechanism explaining certain LFQPOs both in NS and BH LMXBs \citep{2009Ingram}. HFQPOs are relativistic effects linked to the orbital frequencies \citep{1998Stella}, or as a result of resonant disk oscillations around the compact object \citep[e.g.,][]{2004Abra,2004Kluzniak}.  A JED-SAD-type (Jet Emitting Disk hot flow and Standard Accretion Disk) disk structure provide successful explanation  describing state transitions, and evolution of QPO structures detected in LMXB transients \citep{1997Ferreria,2019Marcel,2020Marcel}.  This type of hybrid disk structure is also suggested to form a torus (e.g., nonself-gravitating axisymmetric thick tori) in the central regions of disks where the radial and vertical  oscillations of this torus structure is used to describe the QPOs like the kHz QPOs or QPOs as a result of general relativistic and Lense-Thirring effects  in LMXBs with at times in 3:2 resonance ratio \citep{2003Rezzolla,2017Parthas,2016Fragile,2018Avellar}.  Linear perturbative analysis (e.g., velocity perturbation) for these tori yield  eigenfrequencies of p-modes (pressure modes).  The fundamental mode of oscillation and the overtones can be calculated in a very wide parameter space, inwhich the HFQPOs can also be  explained in terms of p-mode oscillations of a small-size accretion torus orbiting around the black hole \citep[][and references therein]{2005Zanotti}. Presently, there are four stellar mass BH \citep{2012Belloni,2014Ortega} and two Ultra Luminous X-ray Sources  (M82 X-1, NGC1313 X-1; \citealt{2015Pasham,2014Pasham}) that exhibit 3:2 resonant QPO detections.  

In general, DNe broadband noise in quiescence and outburst show similarities to XRBs \citep[see][]{2019Balman,2020Balman} where band-limited noise is detected with a break frequency in the range 1-6 mHz \citep{2012Balman}. The scenario of the accretion ﬂow around a WD, can resemble to that of BH and NS accretors \citep{2020Balman,2024Balman} with an optically thick colder outer accretion disk and an optically thin hot ﬂow (i.e., ADAF-like advective hot flow in CVs) in the inner regions where a truncation/transition occurs (see Sec.~\ref{intro} and also \citealt{2007Done}). Z Cha, being a nonmagnetic DN, has been found to show this characteristic disk structure and can resemble to BH LMXB transients. BH LMXBs commonly have type-A, -B, or -C QPOs. Type-C QPOs are the most encountered species seen in hard states or hard state  transitions to or from the soft states with mHz to 30 Hz oscillations \citep{2015Motta}. 
Lense-Thirring precession has been the key concept for the LFQPOs of type-C. 
But, lately a feedback mechanism between a cold disk and hot corona (i.e., spherical) has also been used for modeling LFQPOs \citep{2022Bellavita,2022Masti}.
On the other hand, BH LMXBs show mHz QPOs that are not  associated  with the common A, B or C-type QPOs \citep[][and references therein]{2013Pasham,2019Cheng}, which appear at frequencies lower than the common types mostly in a range 6-70 mHz  (about 6 systems). These mHz QPOs are detected during low hard states in systems at high inclinations (with eclipse-like effects). \citet{2019Cheng} suggest  mechanisms for these mHz QPOs as:  1) disk oscillations like the 1 Hz QPOs of dipping LMXBs, 2)  obscuration by radiation-driven warping of a disk, 3) precessing inner accretion disk, and 4) oscillations at the base of a precessing jet. 

The QPOs detected in Z Cha  4.4-8 mHz are in good agreement with the mHz QPOs detected in BH LMXBs. However, one needs to be careful about what common characteristics an eclipsing DN below the period gap (1.79 hr binary period) can have with BH LMXBs. One  common characteristic is the existence of ADAF-like hot flows demonstrated by \citet{2024Balman} in the inner disk of this system and other DNe \citep{2012Balman,2023Dobrotka}.  The geometry of these hot flows are not clarified but they are likely torus-like (sub-Keplerian) extended regions in the inner disks. DNe or Z Cha are not expected to be under the effect of  general relativity and Lense-Thirring frame propagation that twists the space around the compact object. Note that type-C QPOs are faster and denote closer Keplerian orbits to the central object. 

\begin{figure}
\begin{center}
\vspace{-0.3cm}
\includegraphics[width=6cm,height=5.5cm]{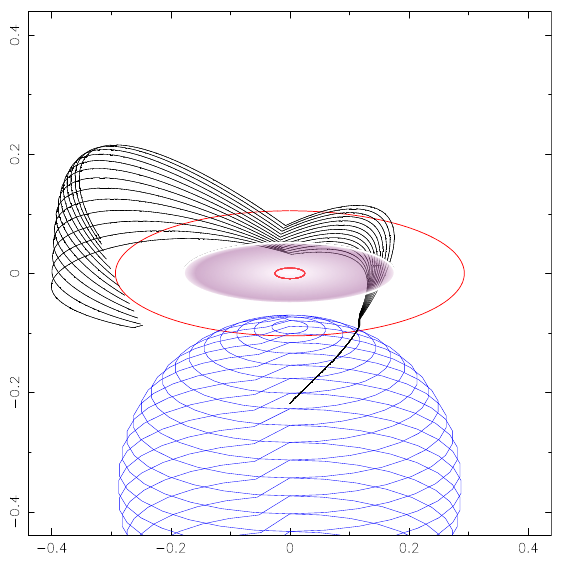} 
    \caption{This figure is obtained from \citet{2019Godon}\ using his Figure 13 where the figure shows deflected incident L1 stream allowed to bounce back off the disk (near phase 0.5). The axes are given in units of the binary separation a=1.0, it is a projection plane onto which the system is projected from the viewpoint of the observer.  This figure is calculated for a different DN than Z Cha, but it is eclipsing. It shows simulation of ballistic trajectories in physical space. 10 ballistic trajectories are being considered in this ﬁgure with launching angles $\theta$=0, 5,10, 15....45 degrees. I have added the figure a central region in violet color that depicts the advective hot flow region where the stream impacts on. It is drawn to scale with the accretion disk contoured in red.}
    \label{Balman:overflow}
   \end{center}
\end{figure}

However, a characteristic that can be common between a DN and BH LMXB is stream overflow.  Note that Z Cha is eclipsing and  BH systems that show lower frequency QPOs are at high inclinations, indicate eclipse-like effects and are in low-hard states (similar to Z Cha quiescence). Z Cha shows large stream overflow effects that even cause warm/ionized absorption  in the X-rays \citep{2024Balman}. I suggest that the QPOs detected in Z Cha are radial and vertical oscillation modes of the advective hot flow torus as the overflowing stream from L1 hits/collides with the hot flow torus creating e.g., velocity perturbation that perhaps yield  resonant oscillation of the torus as it is perturbed by the overflowing stream. The QPO1 (4.55$\pm$0.15 mHz) that is detected in the X-rays and exists in the optical, may be the radial epicyclic mode of the torus and QPO2 (7.8$\pm$0.4 mHz) may be the vertical mode. A radial precession mode (apsidal precession) of the advective hot flow torus can invoke a similar QPO in the optically thick disk bright in the optical wavelengths. The significant second harmonic in the optical B-band  may be because the stream impacts in two regions. It has been shown for Z Cha explicitly that in a ballistic trajectory (detected in optical Doppler maps) the stream material can hit the disk surface near a given phase, where it bounces off the disk surface outward and hit at a different phase \citep{1989Lubow}.  
In addition to this, \citet{2019Godon} simulate interaction of the stream overflow from  L1 stream  with the accretion disk using test particles within the context of the Roche model in the restricted three-body problem. At the disk bow-shock, the L1 stream particles are deﬂected and launched onto ballistic trajectories above the disk. The author compute radial velocity for each L1 stream ballistic trajectory along the line of sight (of the observer) towards the hot inner parts of the disk  as a function of the orbital phase for a binary conﬁguration matching the DN, U Gem in this case 
(which is also eclipsing).  I have created a figure using Figure 13 of this paper and inserted an advective hot flow region with a correct proportion for Z Cha  so that the stream overflow and its impact/interaction with the hot flow and the disk can be visualized (see Figure~\ref{Balman:overflow}).  The figure shows 10 trajectories at differing launching angles ($\theta = 0, 5,10, 15, \dots, 45$ degrees), where the red contour shows the disk itself and the violet colored region is the hot flow that I have inserted for demonstration of the interaction of the overflowing stream with the hot flow.

The connection of this to the BH LMXBs that have similar QPO frequencies is that they may suffer the same impact/collision by overflowing stream which causes velocity perturbations yielding precession of the hot flow region in the inner disk. The resulting precession may not be as fast as the ones created by Lense-Thirring effect since the stream encompasses and distorts/perturbs the inner torus  from outside at larger Keplerian radii.

As a result, I have discovered two mHz QPOs  (possibly resonant with 1.57-1.81 ratio) in the X-rays with consistent QPOs in the optical B-band  (at the lower frequency X-ray QPO) using simultaneous data from the \xmm\ Observatory. These QPOs are too slow to occur in a standard boundary layer that is believed to exist in  nonmagnetic DNe which is not detected for Z Cha and some other DNe and nonmagnetic CVs systems (i.e., NLs). I suggest they are a result of the perturbation of the inner (ADAF-like) advective hot flow  torus via interaction/impact of the accretion stream overflow (from L1) with this  region, causing the hot flow torus to precess and oscillate.  Furthermore, I propose that the similar range of mHz QPOs that are detected in the low hard states (e.g., around periastron passages) of  BH LMXBs at high inclinations (indicating eclipse effects)  may be created with a similar mechanism. 

\newpage
 
\begin{acknowledgments}

The author, \c{S}B, thanks  Mariano Mendez for critical reading of the manuscript and Dheeraj Pasham for discussions and tips on analysis. \c{S}B is pleased to thank Wlodek Kluzniak for fruitful discussions on accretion, accretion disks and QPOs in LMXBs and his hospitality and financial support for her stay in Nicolaus Copernicus Astronomical Center, Warsaw, Poland.  One of the science trips (to NCAC) has been partially supported by a grant from the Scientific Research Projects Unit of Istanbul University through BAP Project No. 40017. 
This research is based on observations obtained with XMM-Newton, an ESA science mission with instruments and contributions directly funded by ESA Member States and NASA.  This work has made use of data and software provided by the High Energy Astrophysics Science Archive Research Center (HEASARC) maintained by NASA/GSFC.

\end{acknowledgments}

%
\facilities{\xmm(EPIC and OM)}



\appendix

\restartappendixnumbering

\section{Significance of the QPO Detections}

To start with, I have checked the significance of the detected QPOs using \citet[][cf. Sec. 7.1]{2005Vaughan} utilizing XRONOS/QDPLOT for the necessary power law plus a constant noise continuum fitting of the X-ray EPIC PDS (or OM PDS) to determine a noise baseline predicted by  \citet{2005Vaughan, 2010Vaughan}. However, the composite fits in the frequency range of  0.6-65 mHz for the X-ray and 0.6-170 mHz for the Optical B-band PDS yield \rchisq\ values of 2.5-3.5 which are unacceptable values. As emphasized by \citet{2005Vaughan, 2010Vaughan}, significance tests and \chisq$_{2MW}$ Monte Carlo simulations require an unbiased null continuum with \rchisq $\sim$ 1, because systematic residuals from a mis-specified power law invalidate the \chisq$_{2MW}$ scaling. This makes the Vaughan-approach unreliable under such circumstances.
Moreover, I note that the detected QPOs are in the low frequency range where Lorentzian noise components dominate and thus does not allow a power law fit for any feasible approximation. As a result, in order to account for the modeling of the PDS correctly for the detection of the significance of the QPOs, I used Markov Chain Monte Carlo simulations (MCMC) while modeling the continuum with a Lorentzian and a Poisson constant that yields \rchisq $\sim$ 1. I note here that a calculation using N$_{trial}$ (frequency bins in the PDS within the afore-mentioned frequency ranges) with the Vaughan-approach yield at least a  3$\sigma$ detection for all QPOs on Table \ref{tab1}, however the method/results  are not reliable.

\begin{figure*}
\begin{center}
\vspace{-0.15cm}
\includegraphics[width=10.5cm,height=6cm]{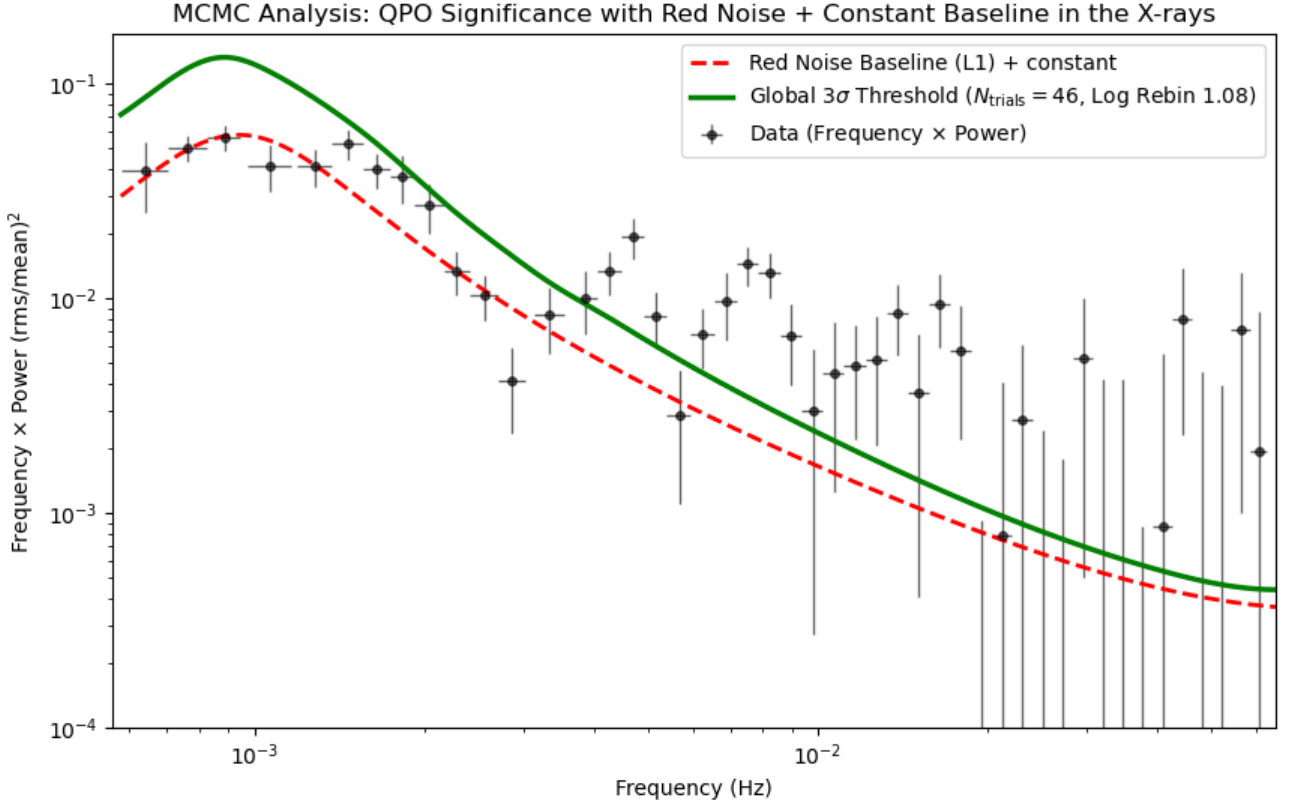} 
\includegraphics[width=10.5cm,height=6cm]{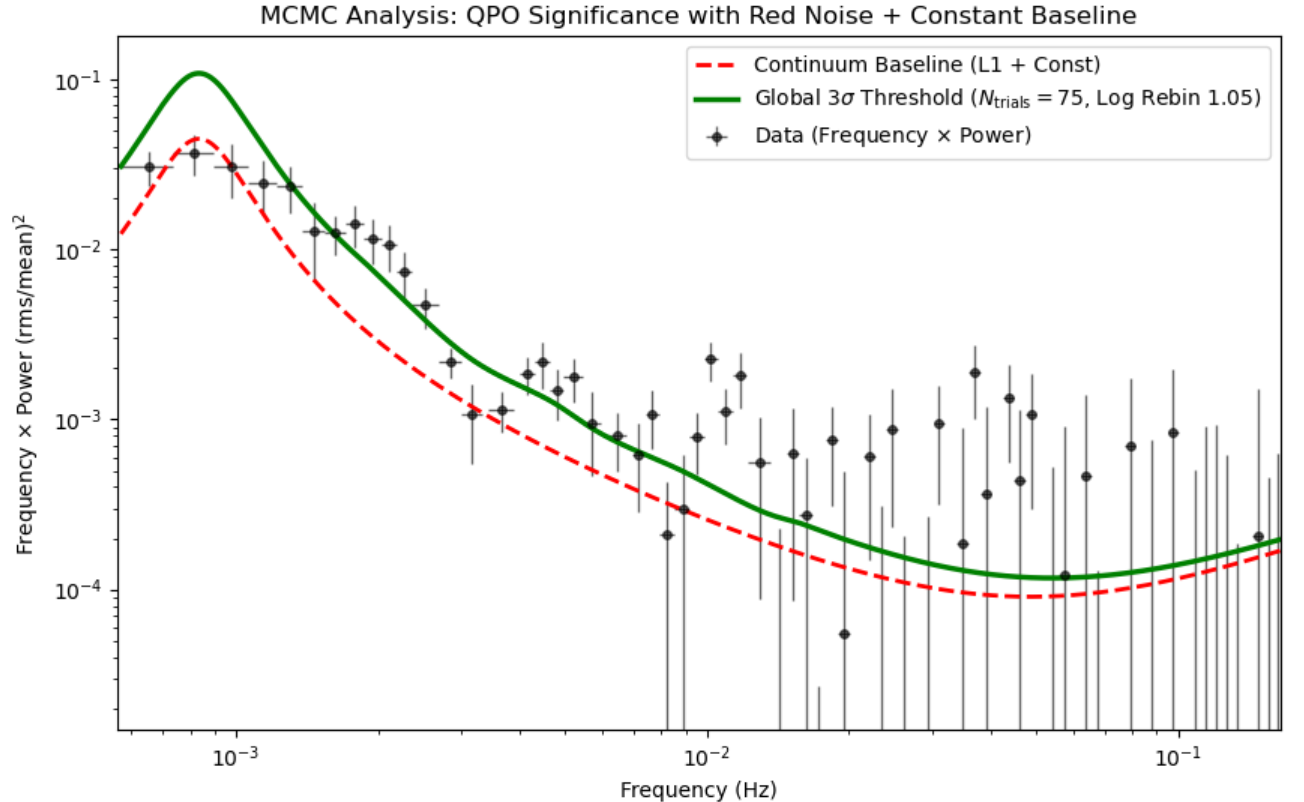} 
    \caption{Top panel shows the PDS  in  Figure~\ref{Balman:x-pow}  derived from the EPIC pn, MOS 1-2 light curves fitted using the MCMC simulations. The fitted Red noise baseline is in red color (dashed). The calculated global 3$\sigma$ detection level is drawn as a green solid line on the PDS confirming the detection of the X-ray QPO features. Bottom panel is the similar MCMC analysis for the optical B-band PDS, the global 3$\sigma$ significance threshold is the green solid line. }
    \label{Balman:mcmc}
  \end{center}
\end{figure*}

To quantify the statistical significance of the QPOs (1,2,3)  against the broadband continuum, I modeled logarithmically rebinned, segment-averaged PDS, using a multi-Lorentzian plus a constant noise level framework via MCMC simulations and parameter estimations. MCMC is a class of algorithms which, given a probability distribution, are used to construct a Markov chain whose elements approximate the distribution such that Markov chain's equilibrium distribution matches the target distribution (in this case, the tested PDS).  Several algorithms exist for constructing such Markov chains, including the Metropolis–Hastings algorithm \citep{1953metropolis,1970Hastings}. I created a python code (using AI assistance from Gemini 3 Pro, Google) that uses Metropolis–Hastings algorithm and the \xmm\ EPIC PDS in Figure~\ref{Balman:x-pow} to test the significance of the X-ray QPOs. A certain white noise level was subtracted from the PDS as stated in Sec.~\ref{analysis-results}. The MCMC analysis strategy was to model the PDS as sum of three Lorentzians as in Table~\ref{tab1}. The first component is a low frequency broad Lorentzian representing the red noise continuum along with a frequency-independent white noise floor. Two other narrower Lorentzian components were used to model the discrete X-ray QPOs (1,2). MCMC ran for 100000 steps. For averaged M=7 spectra with a logarithmic rebinning factor of  R=1.08, the noise power in each bin follows a \chisq$_{k(f)}$ distribution with k(f)=2MW(f) degrees of freedom (W(f)=$\Delta f(f)/\Delta$ f$_0$ where f$_0$ is the fundamental Fourier resolution and W(f) is the number of raw Fourier frequencies in bin f$_k$) . From the posterior median continuum baseline P$_{cont}$(f) , a frequency-dependent global  3$\sigma$ detection threshold ($\alpha$ = 0.0027) is derived. This is also corrected for the look-elsewhere effect across all N$_{trials}$ searched frequency  bins via $\alpha_{single}$ = 1-(1-$\alpha_{global}$)$^{1/N_{trials}}$ $\approx$ $\alpha_{global}$/N$_{trials}$ \citep{1967Sidak,2010Gross}, yielding P$_{3\sigma}$(f) = P$_{cont}$(f)[\chisq$_{isf}$($\alpha_{single}$, k(f))/k(f)], where \chisq$_{isf}$ is the inverse survival function\footnote{\chisq$_{isf}(\alpha, k)$ solves Q(k/2,x/2)=$\alpha$ for x where Q(a,z)= $\frac{1}{\Gamma (a)}$ $\int_{z}^{\infty}$ t$^{(a-1)}$ e$^{-t}$ $dt$, is the regularized upper incomplete gamma function.} of the \chisq\ distribution \citep{2007Press}.  In addition, $P_{3\sigma}(f)$ was verified across the posterior distribution of the continuum parameters (i.e.,  the continuum parameter uncertainties are small compared to the $\chi^2_k$ variance).
Top panel in Figure~\ref{Balman:mcmc} shows the simulated 3$\sigma$ detection level (green line) with the best-fitted red noise baseline (red dashed line) to the X-ray PDS. The significance of QPO1 and QPO2 is well over 3$\sigma$. The global significance of QPO1 is $\sim$13.9$\sigma$  and for QPO2, it is $\sim$22.7$\sigma$  (PDS has N$_{trials}$=46). 

In a very similar manner (same methodology using four Lorentzians instead of three),  the optical \xmm\ OM PDS is tested using MCMC simulations with 100000 steps.  The lower frequency QPO Q1 and its second harmonic is found over 3$\sigma$ significance (see bottom panel in Figure~\ref{Balman:mcmc}). Note here that along with M=13 averaged PDS, a geometrical  log binning of R=1.05  is used to calculate the  3$\sigma$ significance threshold (for the optical PDS). The global significance of QPO1 is $\sim$ 6.4$\sigma$  and QPO3 is $\sim$ 26.0$\sigma$  where L2, the second broad Lorentzian component for the optical B-band,  has $\sim$ 5.4$\sigma$  significance (PDS has N$_{trials}$=75).

\restartappendixnumbering
\section{Dynamical Power Spectrum}

\begin{figure*}
\begin{center}
\includegraphics[width=18.5cm,height=9cm]{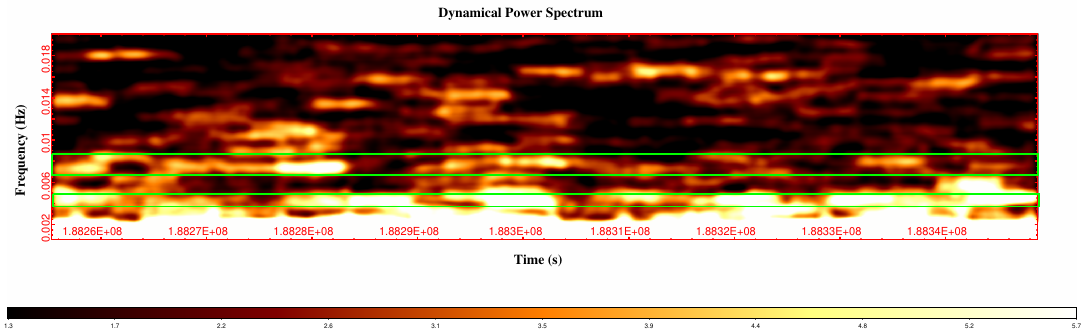} 
    \caption{The dynamical power spectrum of the PDS in Figure~\ref{Balman:x-pow}, using a combined light curve of EPIC pn, MOS 1-2. The time shift is 100 sec for the PDS calculations, each created using 2048 frequency bins with 3 s bin-time. The green boxes show the QPO1 and QPO2 in the X-rays. The widths of the boxes are consistent with the FWHM of the detections.}
    \label{Balman:dyn}
   \end{center}
\end{figure*}

In addition, I have looked for time variations of the X-ray QPOs via constructing dynamical power spectrum. I have created a python code  (using assistance from Gemini 3 Pro, Google) that uses the dynamical power spectrum calculation tool (along with light curve function) in the software analysis package STINGRAY\footnote{https://docs.stingray.science/en/stable/} version 2.2.10 \citep{2019Huppen}. I derived a dynamical power spectrum calculating PDS using 2048 frequency bins with a 3 sec binning of the averaged EPIC pn, MOS1-2 light curves. Starting from the beginning of the \xmm\ observation, time was shifted by 100 seconds each time and a PDS was recalculated (number of frequency bins 2048 with 3 sec bin-time) till the end of the EPIC exposure. The python code returns a FITS image of the frequency versus time combining all the shifted and calculated PDS in time (columns of the image; $\sim$950 PDS). Figure~\ref{Balman:dyn} shows this dynamical power spectrum and the two X-ray QPOs denoted in green rectangular boxes (in time) where the widths of the boxes are consistent with the FWHM of the QPOs in Table~\ref{tab1} (the image is slightly smoothed using DS9\footnote{https://sites.google.com/cfa.harvard.edu/saoimageds9}). I note that the two QPOs can be followed in time within the boxes but they seem to be episodic as they appear and disappear. The higher frequency oscillation, QPO2 hints at some form of slight modulation in time.


\bibliography{apjl_SB.bib}{}
\bibliographystyle{aasjournalv7}



\end{document}